\documentclass[aip,jcp,reprint,amsmath,amssymb,onecolumn,10pt,superscriptaddress,longbibliography]{revtex4-2}
\usepackage{graphicx,array,amsfonts}
\usepackage[utf8]{inputenc}
\usepackage[table]{xcolor}
\usepackage{multirow}
\usepackage{amsthm}
\usepackage{mathrsfs}
\usepackage{textcomp}
\usepackage{booktabs}
\usepackage{makecell}
\usepackage{siunitx}
\usepackage{seqsplit}
\usepackage{longtable}

\usepackage[normalem]{ulem}
\usepackage{hyperref}

\definecolor{darkgreen}{RGB}{0,100,0}

\begin{document}

\title{A theory of signal-to-background optimization in surface-enhanced Raman spectroscopy configurations}

\author{Aurelian Loirette-Pelous}
\email{aurelianjoan.loirettepelous@ehu.eus}
\affiliation{Donostia International Physics Center (DIPC), Paseo Manuel de Lardizabal 4, 20018 Donostia-San Sebastián, Spain}%
\affiliation{Centro de Física de Materiales (CFM-MPC), CSIC-EHU, Paseo Manuel de Lardizabal 5, 20018 Donostia-San Sebastián, Spain}%
\author{Javier Aizpurua}
\email{aizpurua@ehu.eus}
\affiliation{Donostia International Physics Center (DIPC), Paseo Manuel de Lardizabal 4, 20018 Donostia-San Sebastián, Spain}%
\affiliation{IKERBASQUE, the Basque Foundation for Science, María Díaz de Haro 3, 48013 Bilbao, Spain}%
\affiliation{Department of Electricity and Electronics, University of the Basque Country (EHU), 48940 Leioa, Spain}
\author{Ruben Esteban}
\affiliation{Donostia International Physics Center (DIPC), Paseo Manuel de Lardizabal 4, 20018 Donostia-San Sebastián, Spain}%
\affiliation{Centro de Física de Materiales (CFM-MPC), CSIC-EHU, Paseo Manuel de Lardizabal 5, 20018 Donostia-San Sebastián, Spain}%

\begin{abstract}
Surface-enhanced Raman spectroscopy (SERS) is a highly sensitive technique for probing molecular vibrations. However, the metallic resonator providing the electromagnetic enhancement of Raman scattering also introduces a broadband background emission that can prevent the identification of the vibrational lines. To date, the strength of this background relative to the Raman lines remains poorly studied, which hinders the optimization of experimental SERS systems. Here we present a theoretical framework that addresses the molecular SERS signal and accounts for the background emission modeled as metal photoluminescence, which enables us to quantify the signal-to-background ratio in realistic configurations. We first show that this model quantitatively reproduces experimental data in the literature. We then analyze canonical plasmonic systems (a spherical nanoparticle, a nanorod and a spherical nanodimer) to identify the key factors governing the signal-to-background ratio in SERS. We show that this ratio is mostly independent of the resonances of the plasmonic nanostructure, so that the conditions to maximize this ratio differ from those setting up the maximization of the SERS signal itself. Instead, the signal-to-background ratio is strongly decreased by the onset of interband metal absorption, and is very sensitive to the distribution of the electric field in the metal. In particular, we find that the signal-to-background ratio is markedly reduced by larger electric fields in the metallic bulk (as in nanorods) while it can be dramatically enhanced by tightly concentrated fields near the surface where SERS is most active (as in plasmonic gaps). Our framework thus rationalizes previous observations and provides guidelines for optimizing future SERS measurements.
\end{abstract}

\maketitle

\section{Introduction}

Since its discovery in the 1970s \cite{fleischmann1974raman,jeanmaire1977surface,albrecht1977anomalously,moskovits1978surface}, surface-enhanced Raman spectroscopy (SERS) has become a powerful technique for probing molecular vibrations. SERS exploits the plasmonic resonances supported by rough metal surfaces and metallic nanostructures, which strongly concentrate the electromagnetic field and amplify Raman scattering by up to a factor of $\sim10^{10}$ relative to conventional Raman spectroscopy\cite{duan2024theoretical}. As a result, SERS is characterized by exceptional sensitivity, enabling the detection of minute quantities of analyte down to the single-molecule level \cite{kneipp1997single,nie1997probing,xu1999spectroscopy,le2012single,zhang2013chemical}. This sensitivity, combined with the broad tunability of plasmonic nanostructures and ongoing fabrication advances, has made SERS an important fingerprinting  tool in fields as diverse as nanomedicine, biosensing and catalysis \cite{zhang2019visually,langer2020present,yi2025surface,stefancu2024impact}.

\vspace{0.2cm}

\begin{figure}[t]
    \centering
    \includegraphics[width= 0.99\textwidth]{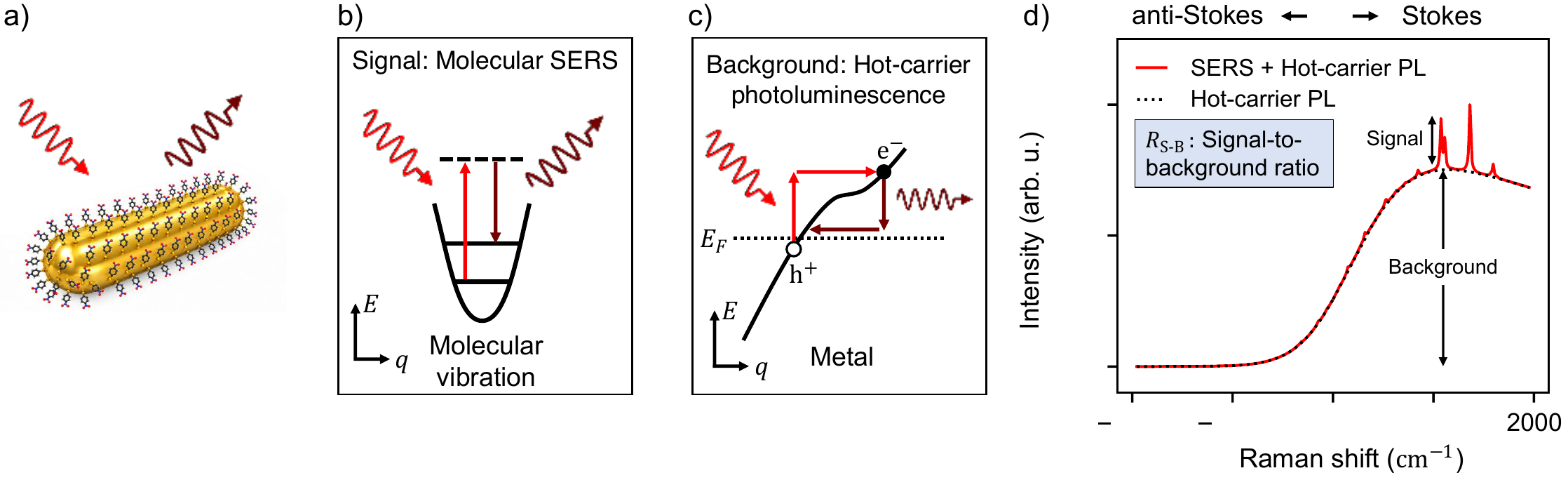}
    \caption{ \textit{Sketch of the system under study}. 
    a): Illustrative sketch of a gold nanorod uniformly covered by a monolayer of molecules. This system is illuminated by laser light (pale red, incident arrow) and emits a radiation in return (dark red, outgoing arrow). 
    b): Light emission by molecular SERS. The incident radiation on a given molecular vibration induces a transition from the vibrational ground state toward a virtual state (dashed black line), immediately followed by a transition from the virtual state toward the first excited state of the vibration. The latter emits a radiation at a lower frequency than the excitation (Stokes process), resulting in an overall inelastic scattering process.
    c) Light emission by hot-carrier photoluminescence (PL) in the metal. The incident radiation is absorbed by the metal, leading to an upward transition from an electronic state below the metal Fermi level ($E_F$) toward a high-energy electronic state. The created hot electron can then recombine radiatively with a hole close to the Fermi level, leading to light emission at a lower frequency than the excitation (Stokes PL).
    d) Sketch of an emission spectrum produced by the system depicted in panel a), considering emission by molecular SERS and by hot-carrier photoluminescence. The SERS signal consists of sharp peaks within the total signal (red line) while the hot-carrier PL consists of a broadband and smooth background (dotted black line). For a given vibrational mode, the signal-to-background ratio $R_{\text{S-B}}$ is defined as the ratio between the SERS signal of this mode (without background) and the hot-carrier PL signal at the SERS peak frequency. The emitted frequency (Raman shift) is defined relative to the incident laser frequency. The emitted intensity is normalized to 1. 
    }
    \label{fig:Scheme_SERS_PL}
\end{figure}

Besides a high sensitivity, experiments also require large signal-to-background ratios to accurately identify the vibrational lines of the molecular species. However, these vibrational lines emitted by SERS compete with a broadband and smooth background (see Fig. \ref{fig:Scheme_SERS_PL}), which is attributed to light emitted by the metal constituting the plasmonic nanoresonator \cite{heritage1979surface,moskovits1985surface,boyd1986photoinduced,khlebtsov2020reexamination}. This background is also enhanced by the plasmonic resonances of the resonator \cite{itoh2006surface,farcau2011evidence,lin2017plasmonic,nam2020plasmonic} and typically limits the achievable signal-to-background ratio to values $\lesssim$ 3.\cite{mahajan2010understanding} In practice, the vibrational lines are commonly isolated by subtracting a fit of the smooth background from the total signal \cite{schulze2005investigation,wang2020statistical,cui2025beyond}, or by using a more sophisticated approach \cite{lin2017plasmonic}. However, these approaches do not eliminate the background perfectly, do not eliminate the shot noise associated with the background and can fail when the SERS lines become small compared to the background level. Furthermore, strategies aiming at optimizing the signal-to-background ratio in the detected signal have remained little explored so far. In particular, most theoretical approaches do not model the absolute strength of the SERS signal together with the background. As a consequence, it remains very challenging to predict the signal-to-background ratio value expected for a given configuration and to determine how to optimize an experiment to maximize this value while keeping a strong SERS signal. 

\vspace{0.2cm}

In this paper, we present a theoretical framework that quantitatively accounts for non-resonant molecular SERS together with a metal photoluminescence background (Fig. \ref{fig:Scheme_SERS_PL}), and use this model to analyze how absolute emitted power and signal-to-background ratio can be optimized in SERS configurations. In our model, the SERS signal from molecules placed in a metallic nanoresonator is calculated using electromagnetic simulations and molecular density functional theory, thereby accounting for both the electric field and chemical enhancement mechanisms underlying SERS. The background light emitted by the metal is modeled as hot-carrier photoluminescence (PL) and is evaluated using a recently introduced model \cite{loirette2024theory,kalyan2025photoluminescence,lee2026}. First, we show that this theoretical framework quantitatively reproduces signal-to-background ratios measured experimentally in the literature, supporting the accuracy of our approach and setting up metal PL as the origin of SERS background. To identify the key factors that maximize SERS relative to the PL background, we analyze canonical plasmonic systems (spherical nanoparticle, nanorods, spherical nanodimer), combining analytical approaches with more accurate numerical results. We show that the signal-to-background ratio, in contrast to the absolute SERS power, is mostly independent of the plasmon resonances of the system, and that it is strongly damped by the onset of metal absorption by interband transitions. Unexpectedly, we find that the main factor governing the signal-to-background ratio is the distribution of the electric field inside the plasmonic resonator, and that a strongly inhomogeneous field can be detrimental in some cases but can help optimize the ratio in other situations. Taken together, our results clarify the factors underlying the signal-to-background ratio and provide guidance to reduce detection limits and improve the accuracy of quantitative SERS measurements.

\section{Theoretical model of SERS and metal PL}\label{sec:theoretical_model}

To model the Raman and background signals emitted in SERS, we study the configuration sketched in Fig. \ref{fig:Scheme_SERS_PL}. This configuration consists of an ensemble of identical molecules arranged in the near field of a metallic nanoresonator (Fig. \ref{fig:Scheme_SERS_PL} (a)). Under laser illumination, this system emits light to the far field via non-resonant surface-enhanced Raman scattering by the molecules (Fig. \ref{fig:Scheme_SERS_PL} (b)), producing sharp peaks corresponding to vibrational modes in the emitted spectrum (red line in  Fig. \ref{fig:Scheme_SERS_PL} (d)). The laser illumination also induces the emission of a broadband and smooth background (dotted black line in Fig. \ref{fig:Scheme_SERS_PL} (d)). In this work, we assume that this background arises solely from hot-carrier photoluminescence by the metal (Fig. \ref{fig:Scheme_SERS_PL} (c)) \cite{mooradian1969,boyd1986photoinduced,beversluis2003,lupton2015,link2015,ren2016,link2019anti}. We thus neglect other mechanisms invoked as alternative origins of this background, most notably molecular fluorescence (as we consider non-resonant SERS) \cite{xu2004unified,johansson2005surface,le2007mechanisms,yoshida2009experimental} and electronic Raman scattering \cite{baumberg2015,carles2015plasmon,baumberg2017}. 

In this section, we present a theoretical framework to model such spectra, for an arbitrary plasmonic nanostructure interacting with the molecular ensemble. We first introduce quantitative models for the molecular SERS signal and the metal PL background, respectively. We then introduce an approximate model to estimate the signal-to-background ratio ($R_{\text{S-B}}$ in Fig. \ref{fig:Scheme_SERS_PL} (d)), which enables us to capture in a simple and transparent way the physics behind this quantity. We finally describe the nanostructure geometries and model parameters used throughout this work.

\subsection{Theoretical framework of Raman emission}\label{sec:theoretical_model_Raman}

We first introduce the previously established model \cite{le2008principles,duan2024theoretical} of the power $dP_{\text{SERS}}$ emitted through non-resonant surface-enhanced Raman scattering by the molecules. We consider the standard spectroscopic configuration in which the Stokes SERS signal is detected and where the identical molecules are in thermal equilibrium with their environment. Under continuous-wave illumination with frequency $\omega_{\text{inc}}$ and intensity $I_{\text{inc}}$, the absolute strength of the Stokes SERS power emitted in the far field including all the prefactors required to perform quantitative calculations can be cast into the form:
\begin{equation}\label{eq:SERS_power}
\begin{split}
    \frac{d^2 P_{\text{SERS}}}{d\Omega d\omega} (\omega,\boldsymbol{u}_{\text{em}},\boldsymbol{e}_{\text{em}}^{\infty}) =   
    \sum_{n=1}^{N_{\text{mol}}^{\text{surf}} } & 
    \underbrace{  \frac{1}{16\pi^3} \frac{\omega^4}{c^4} \sum_{k=1}^{M_{\text{vib}}}  \frac{\gamma_{k} [1+f_{BE}(\hbar\omega_k)]/2}{ (\omega - \omega_{\text{inc}} + \omega_k)^2  + (\gamma_k/2)^2} \frac{ q_{0,k}^2 |R_{k,n}|^2}{\varepsilon_0^2} I_{\text{inc}}}_{\text{Bare Stokes Raman scattering}} \\
    & \times 
    \underbrace{ |\boldsymbol{K}_{\text{em}} (\omega,\boldsymbol{r}_n,\boldsymbol{u}_{\text{em}},\boldsymbol{e}_{\text{em}}^{\infty})|^2 |\boldsymbol{K}_{\text{inc}}(\omega_{\text{inc}},\boldsymbol{r}_n,\boldsymbol{u}_{\text{inc}},\boldsymbol{e}_{\text{inc}}^{\infty})|^2  }_{\text{Electromagnetic enhancement}},
\end{split}    
\end{equation}
where $d^2P_{\text{SERS}}(\omega,\boldsymbol{u}_{\text{em}},\boldsymbol{e}_{\text{em}}^{\infty})/d\Omega d\omega$ is the power that can be detected at frequency $\omega$ in the polarization state defined by the unit vector $\boldsymbol{e}_{\text{em}}^{\infty}$ and in the solid angle $d\Omega$ around the direction of emission $\boldsymbol{u}_{\text{em}}$. 
In the first line of the right-hand side of Eq. (\ref{eq:SERS_power}), 
$\sum_{n=1}^{N_{\text{mol}}^{\text{surf}}}$ denotes a sum over the $N_{\text{mol}}^{\text{surf}}$ identical molecules in the near field of the metallic resonator, whose positions are given by the vectors $\boldsymbol{r}_n$. 
$\sum_{k=1}^{M_{\text{vib}}}$ represents the sum over the $M_{\text{vib}}$ vibrational degrees of freedom of the molecular species under study, with $\omega_k$ and $\gamma_k$ the frequency and decay rate of the molecular vibration $k$, respectively.  $f_{BE}(\hbar\omega_k)= 1/[ \exp(\hbar\omega_k/k_B T) -1]$ is the Bose-Einstein distribution defining the thermal occupation of vibration $k$ at temperature $T$, with $\hbar$ the reduced Planck constant and $k_B$ the Boltzmann constant. 
$q_{0,k}= \sqrt{\hbar/2\omega_k}$ is the (mass-weighted) zero-point amplitude and $R_{k,n}$ the projected Raman tensor of molecule $n$ (see below). Finally, $c$ is the speed of light in vacuum, $\varepsilon_0$ is the vacuum permittivity 
and $I_{\text{inc}}$ the intensity of the incident laser. In the second line of Eq. (\ref{eq:SERS_power}), $\boldsymbol{K}_{\text{inc}}(\omega_{\text{inc}},\boldsymbol{r}_n,\boldsymbol{u}_{\text{inc}},\boldsymbol{e}_{\text{inc}}^{\infty})$ is the enhancement of the incident electric field with frequency $\omega_{\text{inc}}$, direction $\boldsymbol{u}_{\text{inc}}$ and polarization $\boldsymbol{e}_{\text{inc}}^{\infty}$ (unit vector) at the position $\boldsymbol{r}_n$ of the molecule $n$, 
$\boldsymbol{K}_{\text{em}}(\omega,\boldsymbol{r}_n,\boldsymbol{u}_{\text{em}},\boldsymbol{e}_{\text{em}}^{\infty})$ is the enhancement induced by the electromagnetic environment of the  radiation emitted by this same molecule at frequency  $\omega$, direction $\boldsymbol{u}_{\text{em}}$ and polarization $\boldsymbol{e}_{\text{em}}^{\infty}$.  Due to Lorentz reciprocity, $\boldsymbol{K}_{\text{em}}(\omega,\boldsymbol{r}_n,\boldsymbol{u}_{\text{em}},\boldsymbol{e}_{\text{em}}^{\infty})$ can be obtained as the enhancement of the electric field induced at $\boldsymbol{r}_n$ by an incident plane wave with same frequency $\omega$ and polarization $\boldsymbol{e}_{\text{em}}^{\infty}$ and opposite propagation direction $-\boldsymbol{u}_{\text{em}}$  \cite{joulain2005surface,Greffet2018}. 
Additionally, the polarization of $\boldsymbol{K}_{\text{em}}$ and $\boldsymbol{K}_{\text{inc}}$ at the position $\boldsymbol{r}_n$ of a molecule defines the projected Raman tensor: $R_{k,n}= \boldsymbol{K}_{\text{em}}(\boldsymbol{r}_n) \cdot \boldsymbol{R}_k \cdot \boldsymbol{K}_{\text{inc}}(\boldsymbol{r}_n)/(|\boldsymbol{K}_{\text{em}}(\boldsymbol{r}_n)| |\boldsymbol{K}_{\text{inc}}(\boldsymbol{r}_n)|)$ with $\boldsymbol{R}_k$ the Raman tensor of vibration $k$ (frequency, direction and polarization variables are omitted in $\boldsymbol{K}_{\text{em}/\text{inc}}$ for simplicity). 
For completeness, the detailed derivation of Eq. (\ref{eq:SERS_power}) as well as the corresponding expression of the anti-Stokes part of the spectrum is  provided in Section S2 of the Supporting Information.

We note that, when considering the emitted power 
$\frac{d^2 P_{\text{SERS}} }{d\Omega d\lambda}  (\lambda,\boldsymbol{u}_{\text{em}},\boldsymbol{e}_{\text{em}}^{\infty})$ as a function of wavelength $\lambda$, the $\omega^4/c^4$ dependence of the bare Stokes Raman scattering in Eq. (\ref{eq:SERS_power}) must be replaced by a $(2\pi)^5c/\lambda^6$ dependence, given that $d\lambda= \lambda^2 d\omega/(2\pi c)$. 
We also emphasize that, when the metallic resonator is covered by a uniform molecular monolayer, the number of molecules can be expressed through the molecular surface density $\rho_{\text{mol}}^{\text{surf}}$, that is $N_{\text{mol}}^{\text{surf}}= \rho_{\text{mol}}^{\text{surf}} S_{\text{met}}$ with $ S_{\text{met}}$ the metal surface, and the sum over the molecules can be replaced as $\sum_{n=1}^{ N_{\text{mol}}^{\text{surf}} } \to \rho_{\text{mol}}^{\text{surf}} \int_{S_{\text{met}}} \dots d^2 \boldsymbol{r}$.

\subsection{Theoretical framework of hot-carrier photoluminescence}\label{sec:theoretical_model_PL}

We present next a model of the power $dP_{\text{PL}}$ emitted by the metal through hot-carrier photoluminescence. The origin of this emission process is the excitation by the incident laser of hot carriers in the metal, that is, electrons and holes with high energy (up to $\pm \hbar \omega_{\text{inc}}$) relative to the Fermi level of the metal (see Fig. \ref{fig:Scheme_SERS_PL} (c)). Though hot carriers are short-lived ($\sim$ 100 fs) due to efficient electron-electron scattering in the metal, a tiny fraction of the hot carriers can recombine radiatively with electrons or holes lying close to the Fermi level \cite{mooradian1969,sivan2021theory}. The resulting emission is further modulated and amplified by the plasmonic resonances of the metallic nanoresonator. A model including these features has been recently introduced in Refs. \citenum{loirette2024theory,kalyan2025photoluminescence,lee2026}, which is based on combining the framework of fluctuational electrodynamics with the framework of the electronic Boltzmann equation. In particular, fluctuational electrodynamics connects the fluctuations of the metal electronic currents at the origin of PL to the nonequilibrium hot carriers populations \cite{greffet2026unified}, and the electronic Boltzmann equation enables the calculation of the nonequilibrium hot carrier populations \cite{ziman2001electrons,groeneveld1995femtosecond,dubi2019hot}. This model has been found to reproduce quantitatively the dependence of the metal photoluminescence on nanostructure size  \cite{kalyan2025photoluminescence} and the ultrafast photoluminescence dynamics of gold nanorods \cite{lee2026}. It can also reproduce under certain conditions the spectral shape of the emission \cite{loirette2024theory}. Finally, under continuous-wave pumping, the expression for the power $dP_{\text{PL}}$ emitted by metal photoluminescence within this model is (see details in Section S3 of the Supporting Information):
\begin{equation}\label{eq:PL_power}
\begin{split}
     \frac{d^2 P_{\text{PL}}}{d\Omega d\omega} (\omega,\boldsymbol{u}_{\text{em}},\boldsymbol{e}_{\text{em}}^{\infty}) =  &  \frac{1}{16\pi^3} \underbrace{  \frac{\omega^4}{c^4} f_{BE}(\hbar \omega - \hbar \omega_{\text{inc}}) \Theta_{\text{met}}(\omega,\omega_{\text{inc}}) I_{\text{inc}}  }_{\text{Bare metal PL}}
     \\
    & \times  \underbrace{ \int_{V_{\text{met}}}  |\boldsymbol{K}_{\text{em}} (\boldsymbol{r},\omega,\boldsymbol{u}_{\text{em}},\boldsymbol{e}_{\text{em}}^{\infty})|^2 |\boldsymbol{K}_{\text{inc}}(\boldsymbol{r},\omega_{\text{inc}},\boldsymbol{u}_{\text{inc}},\boldsymbol{e}_{\text{inc}}^{\infty})|^2 d^3  \boldsymbol{r} }_{\text{Electromagnetic enhancement}},
\end{split}    
\end{equation}
where $\int_{V_{\text{met}}}$ is an integral over the volume $V_{\text{met}}$ of the metallic nanoresonator and $\Theta_{\text{met}}(\omega,\omega_{\text{inc}})$ is a metal-dependent term containing the sum of all the electronic transitions leading to metal PL. As shown in Eq. (S22) of the Supporting Information, the general form of $\Theta_{\text{met}}(\omega,\omega_{\text{inc}})$ is complex and requires a detailed knowledge of the metal band structure. Nevertheless, when only the transitions between electronic states of the conduction band are considered (intraband transitions, see Fig. 1 (c)), the expression of $\Theta_{\text{met}}$ reduces to (see Section S3.3 of the Supporting Information):
\begin{equation}\label{eq:theta_intrinsic_intraband_metal}
    \Theta_{\text{met}}^{\text{intra}}(\omega,\omega_{\text{inc}}) = \frac{ \omega - \omega_{\text{inc}}}{ \omega }
     \frac{ 4\text{Im}[\varepsilon_{\text{met}}^{\text{intra}}(\omega_{\text{inc}})] \text{Im}[\varepsilon_{\text{met}}^{\text{intra}}(\omega)]}{ W_{ee} (\hbar \omega_{\text{inc}})^2 \,\hbar \omega D_F },
\end{equation}
where $\varepsilon_{\text{met}}^{\text{intra}}$ is the part of the metal permittivity arising from the response of conduction band electrons only (i.e. the Drude response for noble metals), $\text{Im}[\dots]$ indicates the imaginary part, $W_{ee}$ is a constant quantifying electron-electron scattering and $D_F$ is the electronic density of states evaluated at the Fermi level energy.

\subsection{Signal-to-background ratio}\label{sec:theoretical_model_signal_to_background}

Fig. \ref{fig:Scheme_SERS_PL} (d) shows a sketch of an emission spectrum by a system of molecules in the near field of a metallic nanoresonator, which includes the useful molecular SERS signal consisting of sharp peaks at given vibrational modes and a broadband background corresponding to hot-carrier photoluminescence (black dotted line). In order to quantify the relative amplitude of the molecular SERS signal with respect to the hot-carrier PL background, we define the signal-to-background ratio $R_{\text{S-B}}$. We emphasize that the signal we consider is the genuine SERS signal emitted by the molecules, that is, it does not include the contribution of the background to the vibrational lines (see the double arrow with the \textit{signal} label in Fig. \ref{fig:Scheme_SERS_PL} (d)). According to the notation introduced in the previous sections, the signal-to-background ratio can be written as $R_{\text{S-B}}= dP_{\text{SERS}}/dP_{\text{PL}}$, which can be rigorously calculated using the ratio of Eq. (\ref{eq:SERS_power}) to Eq. (\ref{eq:PL_power}). On the other hand, as the resulting expression is complex, we introduce next an approximate minimal model for the signal-to-background ratio that contains the minimal information necessary to understand the underlying physics of both contributions in a simple manner.

A key idea to derive an approximate minimal model of $R_{\text{S-B}}$ is to relate the near field experienced by the molecules to the field inside the metallic nanoresonator. This is done by considering the continuity relation for the normal component of the electric field at the surface, and assuming that the molecules sit on the surface of the metal \footnote{Note that we neglect the variation of the electric field between the outer surface and the molecule (the field is evaluated at 0.5 nm from the surface in the full numerical simulations).} and that only their Raman tensor component perpendicular to the surface contributes to the Raman signal. In addition, this model only considers the intraband contribution to the metal PL, through the use of Eq. (\ref{eq:theta_intrinsic_intraband_metal}) for $\Theta_{\text{met}}$. For a given molecular vibration $k$ with frequency $\omega_{k}$, the signal-to-background ratio at resonance $\omega=\omega_{\text{inc}} - \omega_k$ can thus be written as:
\begin{equation}\label{eq:minimal_model}
\begin{split}
    R_{\text{S-B}}(\omega_{\text{inc}},\omega_k) =  \frac{ |R_{k,\perp \perp}/\varepsilon_0|^2}{ 4  \omega_k^2 \gamma_k}
    W_{ee} D_F \,
    C_{\varepsilon}(\omega_{\text{inc}})  C_{\varepsilon}(\omega_{\text{inc}}-\omega_k) \,
    F_{\boldsymbol{K}}(\omega_{\text{inc}}, \omega_k) \frac{ N_{\text{mol}}^{\text{surf}} }{ V_{\text{met}} },
\end{split}
\end{equation}
where $R_{k,\perp\perp}$ is the component of the Raman tensor in the direction perpendicular to the metal surface, $C_{\varepsilon}(\omega)$ is a factor with dimensions of energy squared and that only depends on the metal and molecule permittivities:
\begin{equation}\label{eq:C_epsilon}
    C_{\varepsilon}(\omega)=  (\hbar\omega)^2 \frac{|\varepsilon_{\text{met}}(\omega)|^2}{ \text{Im}[\varepsilon_{\text{met}}^{\text{intra}}(\omega)] |\varepsilon_{\text{mol}}|^2}, 
\end{equation}
with $\varepsilon_{\text{mol}}$ taken as the permittivity of the environment for isolated molecules and as the permittivity of the layer in the case of a molecular monolayer (see Section \ref{sec:system_of_study}), and $F_{\boldsymbol{K}}$ is a dimensionless factor that quantifies the strength of the normal component of the electric field enhancement at the surface relative to the total enhancement in the whole metal structure:
\begin{equation}\label{eq:F_K}
    F_{\boldsymbol{K}}(\omega_{\text{inc}}, \omega_k) = \frac{
     \frac{1}{ N_{\text{mol}}^{\text{surf}} }
     \sum_{n=1}^{ N_{\text{mol}}^{\text{surf}} } |K_{\text{em}}^{\perp} (\boldsymbol{r}_{n}^-,\omega_{\text{inc}}-\omega_k)|^2 |K_{\text{inc}}^{\perp}(\boldsymbol{r}_{n}^-,\omega_{\text{inc}})|^2 
    }{ \frac{1}{V_{\text{met}}}
    \int_{V_{\text{met}}}  |\boldsymbol{K}_{\text{em}} (\boldsymbol{r},\omega_{\text{inc}}-\omega_k)|^2 |\boldsymbol{K}_{\text{inc}}(\boldsymbol{r},\omega_{\text{inc}})|^2 d^3 \boldsymbol{r}  }
\end{equation}
with $K_{\text{em/inc}}^{\perp}$ the normal component of the electric field enhancement at the emission and excitation frequencies at the metal position $\boldsymbol{r}_{n}^-$ just below the surface where the molecule $n$ is located. We emphasize that the factors $K_{\text{em/inc}}^{\perp}(\boldsymbol{r}_{n}^-)$ in Eq. (\ref{eq:F_K}) result from the continuity relation $\varepsilon_{\text{mol}} K_{\text{em/inc}}^{\perp}(\boldsymbol{r}_{n}) = \varepsilon_{\text{met}} K_{\text{em/inc}}^{\perp} (\boldsymbol{r}_{n}^-)$ for the normal fields at the interface \cite{benisty2022introduction}, so that Eq. (\ref{eq:F_K}) only depends on the electric fields inside the metal. Direction and polarization variables have been omitted in Eq. (\ref{eq:F_K}) for simplicity. We also note that if the electric field is homogeneous inside the metallic nanoresonator, $F_{\boldsymbol{K}}$ reduces to the projection of the incident and emitted field polarizations on the surface normal (that corresponds to the molecular orientation), averaged over all the molecular positions. Hence, $F_{\boldsymbol{K}}=$ 1 when all the molecules are deposited on a surface perpendicular to the electric field in the resonator. On the other hand, strongly inhomogeneous fields can lead to $F_{\boldsymbol{K}}$ being much smaller or much larger than one, if the fields inside the particle are concentrated near the interior or near the interface, respectively. These different situations are analyzed in detail in Section \ref{sec:optimization}.

\subsection{Systems under study and parameters of the model}\label{sec:system_of_study}

In this work, to discuss the insights that can be gained from the equations of the PL and Raman emission, we consider three prototypical plasmonic nanoresonators: spherical nanoparticles, nanorods and spherical nanodimers. We introduce next these structures and the parameters used to model them. Specifically, we analyze in Section \ref{sec:optimization} a gold spherical nanoparticle with a diameter of 46 nm, covered by a uniform monolayer of molecules. This nanoparticle is characterized by a nearly uniform inner electric field and a dipolar plasmon resonance close to 530 nm. In Sections \ref{sec:validation} and \ref{sec:optimization}, we analyze various gold nanorods covered by a uniform monolayer of molecules, with an aspect ratio chosen to locate their dipolar plasmon resonance in the visible/near-infrared range. In Section \ref{sec:optimization}, we also analyze a dimer of 80 nm-diameter gold nanospheres with a 1 nm gap. In this case, a single molecule inside the gap is considered. 

Electromagnetic calculations of the optical response of these nanostructures are performed using the Boundary Element Method through the MNPBEM toolbox in the retarded mode \cite{de2002retarded,hohenester2012mnpbem}. We use the permittivity of gold measured by Johnson and Christy \cite{johnson1972optical}. The electric field inside the metal is evaluated at the center of the cells discretizing the nanoresonator. When the nanoresonator is covered by a uniform molecular monolayer, the latter is described as a layer of 1 nm thickness with refractive index $n_{\text{mol}}=$ 1.62 (Ref. \citenum{jakubowicz2005adsorption}) and use in Eq. (\ref{eq:SERS_power}) the electric field enhancement in the middle of the layer (i.e. 0.5 nm from the surface). The environment is modeled through a constant refractive index $n_{\text{env}}=$ 1.33 corresponding to water. For simplicity, we neglect the fact that experimental detection of the total emitted power involves a microscope objective with a given numerical aperture, and only calculate the power emitted in a single direction. We further consider that the incident and emitted radiation have opposite directions and same polarizations, so that a single calculation provides the electric field enhancement at both the incident and emitted frequencies. Accordingly, we write $\boldsymbol{K}_{\text{inc}}= \boldsymbol{K}_{\text{em}} \equiv \boldsymbol{K}$ below. Finally, we note that convergence of all calculations has been carefully checked.

Additionally, modeling of metal PL emission requires the evaluation of the metal-dependent term $\Theta_{\text{met}}$. For the intraband form $\Theta_{\text{met}}^{\text{intra}}$ given in Eq. (\ref{eq:theta_intrinsic_intraband_metal}), we use a Drude model for the permittivity of gold fitted to the data of Johnson and Christy \cite{johnson1972optical}, $\varepsilon_{\text{met}}^{\text{intra}}(\omega)= \varepsilon_{\infty} - \omega_p^2/(\omega^2 + i\omega \gamma_D)$ with $\varepsilon_{\infty}=$ 9.8, $\hbar\omega_p=$ 9.02 eV and $\hbar\gamma_D=$ 68 meV. We also use the representative values for gold $\hbar W_{ee}= \num{11.2e-3}$ eV$^{-1}$ and $D_F=$ 17.2 eV$^{-1}$.nm$^{-3}$.\cite{brown2016ab} For the general form of $\Theta_{\text{met}}$ given in Eq. (S22) of the Supporting Information, which includes the contribution of interband transitions, we use the same Rosei model approach and parameters presented in our previous work \cite{lee2026}.

Last, we discuss the molecular parameters used. In all this work, we consider the 4-nitrothiophenol molecule (4-NTP, also known as 4-nitrobenzenethiol), whose SERS properties have been extensively studied in the context of hot-carrier photocatalysis \cite{choi2016metal,cho2017surface,keller2018ultrafast,golubev2018plasmonic,sun2019role,koopman2020decoding,pei2025quantifying} and mid-infrared nonlinear spectroscopy \cite{zheng2025single,bell2025coherent,xie2026continuous}. For the vibrational frequencies and Raman tensors, we use values previously calculated using density functional theory considering a single molecule attached to 19 atoms of gold \cite{loirette2026addressing,dataset_loirette2026}. Accordingly, our model includes the chemical enhancement contribution to SERS that is induced by the binding of a molecule to the atoms of a gold surface \cite{boto2024theoretical}. Next, we use a single constant decay rate $\hbar \gamma_k=$ 2.48 meV (20 cm$^{-1}$) and a frequency rescaling factor $0.977$ for all the vibrations. In Section \ref{sec:optimization}, to analyze the absolute SERS signal and signal-to-background ratio, we specifically focus on the nitrogen-oxygen (N-O) stretching vibrational mode of the nitro group in the 4-NTP molecule, which corresponds to the vibrational mode of 4-NTP with the highest Raman response. The frequency of this mode is $\omega_k=$ 1362 cm$^{-1}$. Finally, we consider the uniform density $\rho_{\text{mol}}^{\text{surf}}=$ 5 molecules.nm$^{-2}$ in the case of 4-NTP monolayers \cite{khlebtsov2020reexamination,mueller2022collective}.

\section{Results}

\subsection{Discussion and validation of the theoretical model}\label{sec:validation}

\begin{figure}[t]
    \centering
    \includegraphics[width= 0.75\textwidth]{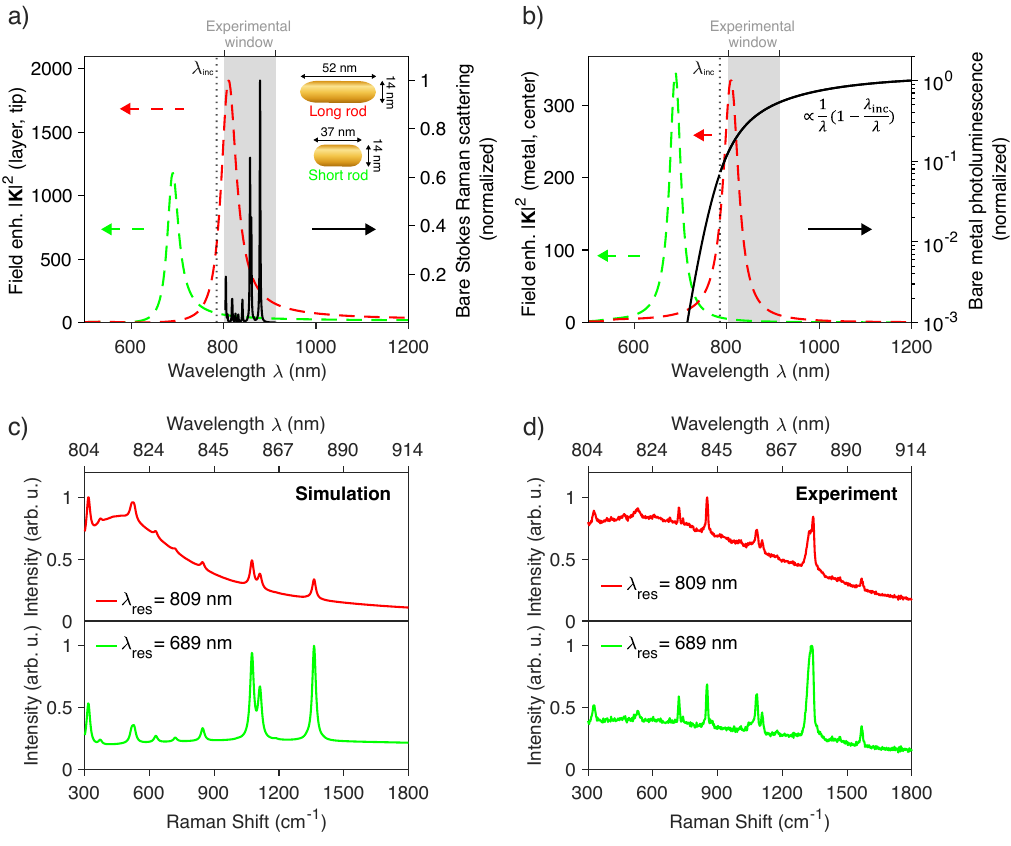}
    \caption{ \small{ \textit{General principles of SERS and metal PL and theory-experiment comparison for gold nanorods covered with a monolayer of 4-NTP}. We study two nanorods consisting of a short rod with 37 nm length, 14 nm diameter and $\lambda_{\text{res}}=$ 689 nm longitudinal plasmon resonance (data in green in the figure) and a longer rod with 52 nm length, 14 nm diameter and $\lambda_{\text{res}}=$  809 nm longitudinal plasmon resonance (data in red). 
    a): Electric field enhancement squared inside the molecular layer at the tip of the nanorods ($|\boldsymbol{K}|^2$, left axis, dashed lines) and bare Stokes Raman scattering spectrum defined by Eq. (\ref{eq:SERS_power}) (right axis, solid black line). The bare Raman intensity corresponds to the Raman signal obtained without plasmonic enhancement by the nanoparticle, and is normalized to 1 and only shown within the detection spectral range indicated in gray. The wavelength of the incident laser is 785 nm (dotted black line).
    b): Electric field enhancement squared evaluated at the center of the nanorod ($|\boldsymbol{K}|^2$, left axis, dashed lines), and bare metal PL defined in Eq. (\ref{eq:PL_power}) (right axis, solid black line). The bare PL intensity corresponds to the metal emission obtained without plasmonic enhancement by the nanoparticle, and is normalized to 1 and shown in logarithmic scale. The wavelength of the incident laser is 785 nm (dotted black line). 
    c) Normalized Stokes SERS + background spectrum simulated using Eqs. (\ref{eq:SERS_power}-\ref{eq:PL_power}), for the long rod resonant at $\lambda_{\text{res}}=$ 809 nm (top panel) and for the short rod resonant at $\lambda_{\text{res}}=$ 689 nm (bottom panel). The Raman shift range corresponds to the wavelength range shown in gray in panels a) and b). 
    d) Normalized Stokes SERS + background spectrum experimentally measured for the long rod resonant at $\lambda_{\text{res}}=$ 809 nm (top panel) and for the short rod resonant at $\lambda_{\text{res}}=$ 689 nm (bottom panel). The measurements are performed in solutions with two gold nanorod batches whose average resonance wavelength and geometry correspond to the simulated nanorods. Reprinted with permission from Ref. \citenum{khlebtsov2023surface}. 
    The simulations of $|\boldsymbol{K}|^2$ in panels (a-c) are performed on single gold nanorods using an incident plane wave with direction (resp. polarization) perpendicular (resp. parallel) to the long axis of the nanorod. 
    }
    }  
    \label{fig:theory_experiment_validation}
\end{figure}

In this section, we discuss the physics contained in the model for molecular SERS and metal hot-carrier photoluminescence background defined in Eqs. (\ref{eq:SERS_power}),(\ref{eq:PL_power}) and assess the validity of the model through a comparison with previously published experimental data. To this end, we focus on two single gold nanorods with 14 nm diameter, one with length 37 nm so that its longitudinal plasmon resonance is at $\lambda_{\text{res}}=$ 689 nm (hereafter short rod), and another one with length 52 nm so that $\lambda_{\text{res}}=$ 809 nm (hereafter long rod). These two rods are uniformly covered by a molecular monolayer (4-NTP, see Section \ref{sec:system_of_study}) and illuminated at $\lambda_{\text{inc}}=$ 785 nm ($\hbar\omega_{\text{inc}}=$ 1.579 eV).

We start by summarizing some basic knowledge about SERS. The brackets below Eq. (\ref{eq:SERS_power}) show that the SERS signal can be obtained from the product of the Raman scattering signal of the bare (i.e. isolated) molecules and an electromagnetic enhancement factor. This enhancement factor is caused by the local electromagnetic enhancement at the molecular positions of the incident and emitted fields (evaluated at the incident and emitted frequencies, respectively) induced by the plasmonic resonances of the metallic nanoparticle. We note that the local field enhancement at the emission frequency is connected with the emitted intensity through reciprocity, as already discussed in Section \ref{sec:theoretical_model_Raman}.
In Fig. \ref{fig:theory_experiment_validation} (a), the bare Raman scattering spectrum (black line, right axis) shows many peaks corresponding to the various vibrational modes of the 4-NTP molecule. For $\lambda > \lambda_{\text{inc}}$, these peaks result from Stokes Raman scattering processes and their amplitude is mostly governed by an interplay between the Raman tensor amplitude squared ($|R_{k,n}|^2$) and a $1/\lambda^6$ wavelength dependence arising from the $\omega^4 d\omega$ term in Eq. (\ref{eq:SERS_power}) (see discussion at the end of section \ref{sec:theoretical_model_Raman}). 
Instead, the anti-Stokes Raman signal ($\lambda < \lambda_{\text{inc}}$) is not shown in the figure, as it is exponentially reduced due to the small vibrational occupations at room temperature ($f_{BE} \approx e^{-\hbar \omega_k/k_B T}$ in Eq. (S15) of the Supporting Information).
On the other hand, the left axis in Fig. \ref{fig:theory_experiment_validation} (a) corresponds to the square of the electric field enhancement ($|\boldsymbol{K}|^2$) experienced by a molecule at the tip of the two nanorods, plotted as a function of wavelength (long rod: red dashed line; short rod: green dashed line). This quantity shows that the electric field is strongly enhanced at wavelengths corresponding to the lowest-energy plasmonic (longitudinal) resonance of the nanorods. Accordingly, the Raman signal can be enhanced by several orders of magnitude when the nanorod resonance lies close to the illumination wavelength ($\lambda_{\text{inc}}=$ 785 nm), as it is the case for the long rod (red dashed line). This huge electromagnetic enhancement is the basic principle behind surface-enhanced Raman spectroscopy. We note, though, that the well-known scaling $dP_{\text{SERS}} \propto |\boldsymbol{K}(\lambda_{inc})|^4$ given by the approximation $|\boldsymbol{K}(\lambda)|\approx |\boldsymbol{K}(\lambda_{inc})|$ in Eq. (\ref{eq:SERS_power}) is only roughly satisfied in the present system, as the field enhancement varies significantly between the incident wavelength (vertical dotted black line) and the relevant experimental window (gray area).

We analyze next the contribution of the metal photoluminescence to the total emitted signal. Equation (\ref{eq:PL_power}) shows that, similar to SERS, the PL power can be separated into a bare metal PL term and an electromagnetic enhancement factor (as indicated by the brackets below the equation). The quantities underlying these two terms are plotted in Fig. \ref{fig:theory_experiment_validation} (b) for the same two gold nanorods as in panel (a), using the full expression of $\Theta_{\text{met}}$ (see Section \ref{sec:theoretical_model_PL}). The bare metal PL (black line, right axis) has a fast exponential decay with decreasing wavelength in the range $\lambda < \lambda_{\text{inc}}$ and a much slower $(1-\lambda_{\text{inc}}/\lambda)/\lambda$ wavelength dependence for $\lambda > \lambda_{\text{inc}}$. These respective fast and slow variations are largely explained by the Bose-Einstein distribution factor $f_{BE}$, similarly as for the Raman scattering. On the other hand, the left axis and dashed lines show the square of the field enhancement at the center of the nanorod. This quantity exhibits the same resonant behavior with wavelength as the field on the molecular layer (left axis of Fig. \ref{fig:theory_experiment_validation} (a)), though the maximum value of the field enhancement in the metal is strongly reduced by the screening of the metal electrons ($|\varepsilon_{\text{met}}|\gg \varepsilon_{\text{mol}}$, see Section \ref{sec:optimization}). We finally note that the electromagnetic enhancement factor in the metal PL has a similar scaling with field enhancement as in SERS, that is, it also depends on the product of the squared field enhancement evaluated at the incident and emitted wavelengths ($|K_{\text{inc}}|^2 |K_{\text{em}}|^2$), although this field enhancement is evaluated inside instead of outside the particles.

After this analysis of the factors behind molecular SERS and metal PL, we plot in Fig. \ref{fig:theory_experiment_validation} (c) the total signal (SERS+background PL) calculated using Eqs. (\ref{eq:SERS_power}-\ref{eq:PL_power}) and the full numerical model of $\Theta_{\text{met}}$ for the two nanorods (long rod, $\lambda_{\text{res}}=$ 809 nm, red line; short rod, $\lambda_{\text{res}}=$ 689 nm, green line). We consider a full coverage of the nanorods by the molecules, rather than the sole molecules at the tips considered in Fig. \ref{fig:theory_experiment_validation} (a), and the integral of the field enhancement over the whole metal, rather than the enhancement at the center of the gold rod considered in Fig. \ref{fig:theory_experiment_validation} (b). Figure \ref{fig:theory_experiment_validation} (c) shows two prominent features. First, the simulated SERS signal and PL background are of the same order of magnitude, with a signal-to-background ratio in the range $\sim 0-4$. Second, the background intensity is flat for the short rod while it is peaked at the rod resonance for the long rod. Indeed, in the accessible wavelength window (gray area in Fig.  \ref{fig:theory_experiment_validation} (b)), the slow increase of the bare metal PL is compensated by the slow decay of $|\boldsymbol{K}|^2$ for the short rod and can be neglected with respect to the sharp peak of $|\boldsymbol{K}|^2$ for the long rod.

Finally, we show in Fig. \ref{fig:theory_experiment_validation} (d)
experimental measurements of the total signal (molecular SERS+background PL). These measurements have been previously reported in Ref. \citenum{khlebtsov2023surface}. They have been obtained in solution, using two batches of nanorods in which the average rod lengths and diameters correspond to the two rods that we simulated. The molecular species used in the experiment is also 4-NTP, which forms a monolayer on the rod surface. As the experiments measure a solution while a single particle is considered in the simulations, we are not expecting perfect agreement and we do not compare the absolute signal. We focus instead on comparing the general behavior of the ratio between SERS and PL background intensity. Figure \ref{fig:theory_experiment_validation} (d) shows that the measurements are in good overall agreement with the simulations in Fig. \ref{fig:theory_experiment_validation} (c): (i) The flat (green line) and peaked (red line) shape of the measured background signal correlate well with the simulations. We attribute the broader peak in the measurement for the long rod to the inhomogeneity of the rod size distribution in the solution \cite{khlebtsov2023surface}. (ii) Crucially, the measured signal-to-background ratio lies in the range $\sim 0-3$, close to that obtained in the simulations. Therefore, this good experiment-theory agreement supports the validity of the theoretical framework described in this work. Interestingly, as the theoretical simulations only consider the contribution of PL to the background, these results also suggest that the origin of SERS background in the studied system is metal photoluminescence instead of electronic Raman scattering.

\subsection{Quantification of the signal-to-background ratio in canonical nanostructures and optimization strategies}\label{sec:optimization}

To understand the implications of our theoretical framework for experiments, we study next its predictions for three different configurations: a spherical nanoparticle, nanorods and a spherical nanodimer. This analysis enables us to evidence the main factors governing the signal-to-background ratio, and to examine to what extent this optimization is compatible with the well-understood maximization of the absolute strength of the Raman signal (i.e. with the sensitivity).

\begin{figure}[t]
    \centering
    \includegraphics[width= 0.9\textwidth]{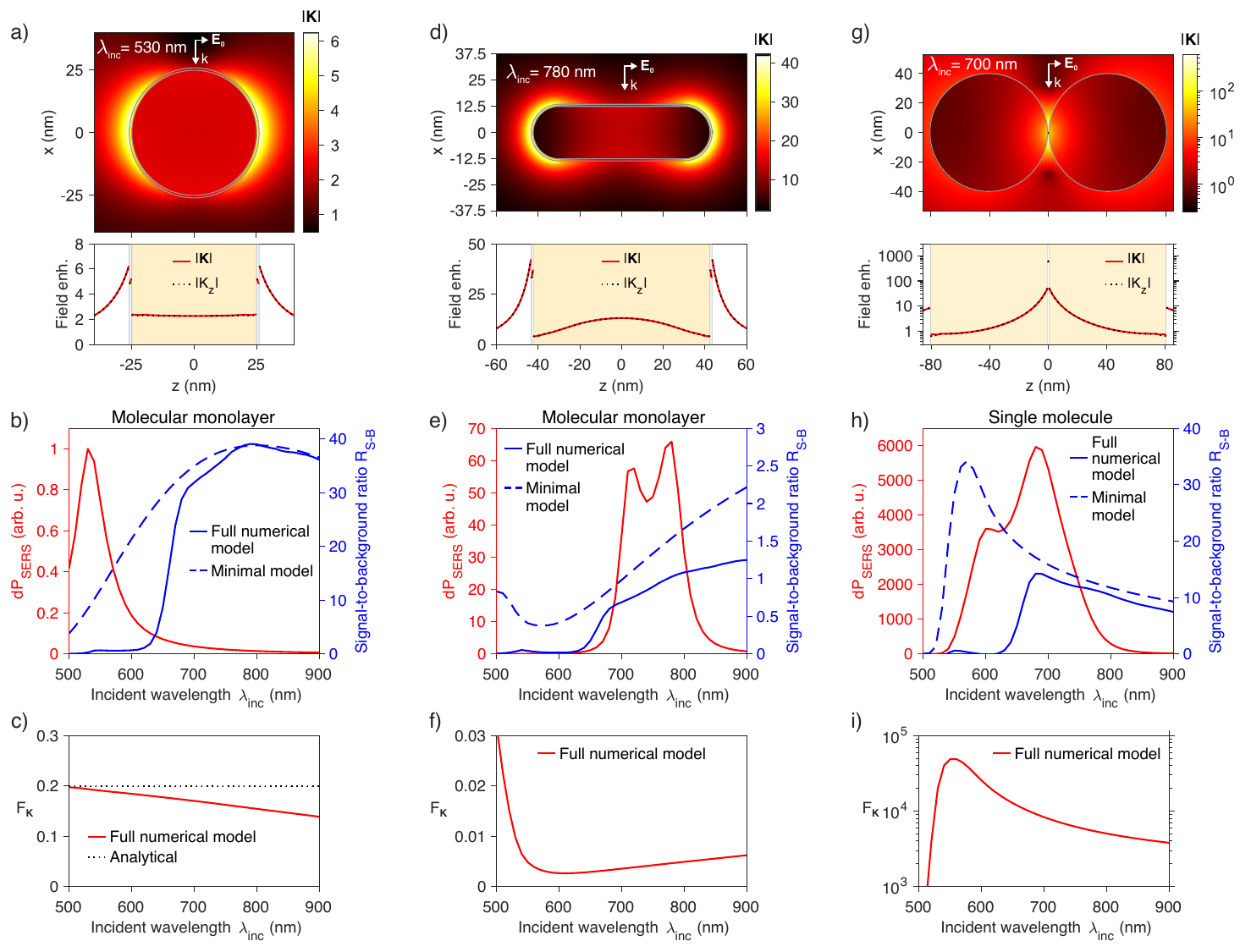}
    \caption{ \small{ \textit{Comparison of the SERS power and signal-to-background ratio for various canonical nanostructures}}. The SERS power and signal-to-background ratio are calculated at the frequency $\omega_k=$ 1362 cm$^{-1}$ of the main SERS-active vibrational mode of 4-NTP and for various nanostructures: (a-c) a gold spherical nanoparticle, (d-f) a gold nanorod and (g-i) a spherical nanodimer. 
    a),d),g): Enhancement of the electric near field induced by an incident plane wave at the plasmon resonance wavelength: $\lambda_{\text{res}}=$ 530 nm for the sphere in a), $\lambda_{\text{res}}=$ 782.5 nm for the rod in d) and $\lambda_{\text{res}}=$ 700 nm for the dimer in g). The top panels show two-dimensional maps of the absolute value of the field enhancement in the $(x,z)$ plane for $y=$ 0. The bottom panels show one-dimensional cuts along the $z$ direction, for $x=y=$ 0. In the three panels, the field enhancement is calculated considering an incident plane wave with direction $k$ along the $x$ axis and polarization $\boldsymbol{E}_0$ along the $z$ axis. The solid red (resp. dotted black) lines in the bottom panels show the absolute value (resp. $z$-polarized component) of the field enhancement. For clarity, data are plotted in logarithmic scale in panel g). 
    b),e),h): Emitted SERS power (red lines, left axis) and signal-to-background ratios (blue lines, right axis) as a function of wavelength for b) a spherical nanoparticle, e) a nanorod and h) a spherical nanodimer. The SERS power and the signal-to-background ratio are calculated for the N-O stretching vibrational mode of the nitro group in the 4-NTP molecule, which has a frequency of $\omega_k=$ 1362 cm$^{-1}$. In the three panels, the SERS power is normalized to the maximum SERS power for the spherical nanoparticle. The SERS power is calculated using Eq. (\ref{eq:SERS_power}). The signal-to-background ratio is calculated using Eqs. (\ref{eq:SERS_power}),(\ref{eq:PL_power}) for the full numerical model (solid blue lines) and using Eq. (\ref{eq:minimal_model}) for the minimal model (dashed blue lines). 
    c),f),i): Factor $F_{\boldsymbol{K}}$ as a function of wavelength. $F_{\boldsymbol{K}}$ is related to the average strength of the normal component of the electric field enhancement at the surface relative to the enhancement in the whole metal. It is calculated using Eq. (\ref{eq:F_K}) for the full numerical model (red lines). The dotted black line in panel c) corresponds to the analytical solution $F_{\boldsymbol{K}}=$ 0.2 of Eq. (\ref{eq:F_K}) obtained for a spherical nanoparticle when the electric field is uniform and fully polarized along $z$. For clarity, data are plotted in logarithmic scale in panel i).
    }  
    \label{fig:summary_sphere_rod_dimer}
\end{figure}

\textit{Gold spherical nanoparticle}. We analyze first the case of a spherical nanoparticle uniformly covered with a molecular monolayer of 4-NTP. In particular, we consider in Fig. \ref{fig:summary_sphere_rod_dimer} (a-c) a gold nanoparticle with a diameter of 46 nm and a dipolar plasmon resonance wavelength $\lambda_{\text{res}}=$ 530 nm (not shown), and study the vibrational mode of 4-NTP with the highest SERS activity, whose vibrational line has frequency $\omega_k=$ 1362 cm$^{-1}$. Overall, Fig. \ref{fig:summary_sphere_rod_dimer} (b) shows that in this case the maximum SERS signal and signal-to-background ratio are decoupled. Specifically, Fig. \ref{fig:summary_sphere_rod_dimer} (b) shows that the maximum SERS power calculated with Eq. (\ref{eq:SERS_power}) (red line, left axis) is reached when the illumination is resonant with the dipolar plasmon mode of the nanoparticle ($\lambda_{\text{inc}} \approx \lambda_{\text{res}} =$ 530 nm). In contrast, the signal-to-background ratio calculated with the full numerical model given by Eqs. (\ref{eq:SERS_power}),(\ref{eq:PL_power}) (blue solid line, right axis in  Fig. \ref{fig:summary_sphere_rod_dimer} (b)) gives small values ($R_{\text{S-B}} \leq$ 1) in the range $\lambda_{\text{inc}}=$ 500$\to$620 nm and much larger values ($R_{\text{S-B}} \geq$ 25) in the range $\lambda_{\text{inc}}=$ 680$\to$800 nm, with a maximum $R_{\text{S-B}} =$ 40 at $\lambda_{\text{inc}}\approx$ 780 nm.

To further analyze $R_{\text{S-B}}$, we first consider the range 680 nm $\leq\lambda_{\text{inc}}\leq$ 900 nm, where the minimal model is a good approximation of the full numerical results (compare solid and dashed blue lines in Fig. \ref{fig:summary_sphere_rod_dimer} (b)). According to the minimal model (Eq. (\ref{eq:minimal_model})), the frequency dependence of $R_{\text{S-B}}$ is governed by the permittivity of gold through $C_{\varepsilon}(\omega_{\text{inc}})$ and $C_{\varepsilon}(\omega_{\text{inc}}-\omega_k)$ and by the electric field distribution inside the spherical nanoparticle through the parameter $F_{\boldsymbol{K}}$. Here, as the field inside the sphere remains almost spatially constant (Fig. \ref{fig:summary_sphere_rod_dimer} (a)), the factor $F_{\boldsymbol{K}}$ reduces to the integral over the surface of the projection of the field enhancement vector $\boldsymbol{K}$ onto the surface normal vector (with $\boldsymbol{K}$ mostly along the $z$ axis, see bottom panel of Fig. \ref{fig:summary_sphere_rod_dimer} (a)). For a sphere, this integral can be evaluated analytically and yields $F_{\boldsymbol{K}}=$ 1/5. The good agreement between this analytical value of $F_{\boldsymbol{K}}$ and the result of the full numerical calculation as a function of incident wavelength is shown in Fig. \ref{fig:summary_sphere_rod_dimer} (c). As a consequence, the frequency dependence of $R_{\text{S-B}}$ is only governed by a factor $\omega_{\text{inc}}^2(\omega_{\text{inc}}-\omega_k)^2$ and by the material properties.

On the other hand, the short-wavelength region 500 nm $\leq \lambda_{\text{inc}} \leq$ 680 nm is characterized by the onset of interband transitions in gold \cite{guerrisi1975splitting}. These transitions are much more efficient at absorbing and emitting light than the intraband transitions sketched in Fig. \ref{fig:Scheme_SERS_PL} (c) \cite{brown2016nonradiative,lee2026}, so that they enhance the light emission by hot-carrier PL that gives rise to the background in the spectra at large energies. Hence, 
the interband transitions strongly reduce the signal-to-background ratio for $\lambda_{\text{inc}}\lesssim$ 680 nm, as can be observed in the results of the full numerical model in Fig. \ref{fig:summary_sphere_rod_dimer} (b) (solid blue line). Note that the minimal model cannot capture this effect as it only considers the intraband contribution to the response of the metal.

In summary, the analysis of the signal-to-background ratio $R_{\text{S-B}}$ of the light emitted by the spherical nanoparticle evidences that: (i) Within the electrostatic approximation for the optical response, the frequency dependence of the signal-to-background ratio for a spherical nanoparticle is only governed by its material properties. The signal-to-background ratio is thus mostly decoupled from the absolute SERS power, which is mainly governed by the plasmonic resonances of the system. (ii) Interband transitions in the metal strongly reduce the signal-to-background ratio. Hence, the maximization of the signal-to-background ratio requires operation at wavelengths above the onset of these transitions.

\textit{Gold nanorods.} We analyze next the case of a spherocylindrical gold nanorod uniformly covered with a molecular monolayer. We consider in Fig. \ref{fig:summary_sphere_rod_dimer} (d-f) a gold nanorod with the same volume as the previous spherical nanoparticle ($V_{\text{met}}=$ \num{5e4} nm$^3$) and with an aspect ratio of 3.4, leading to a longitudinal plasmon resonance at $\lambda_{\text{res}}=$ 782.5 nm, close to the theoretical maximum of $R_{\text{S-B}}$ predicted by the term $C_{\varepsilon}(\omega_{\text{inc}}) C_{\varepsilon}(\omega_{\text{inc}}-\omega_k)$. 
Fig. \ref{fig:summary_sphere_rod_dimer} (e) shows the SERS power at frequency shift $\omega_k=$ 1362 cm$^{-1}$ (i.e. at the Raman line maximum of the N-O stretching mode, solid red line in the figure) as a function of the incident wavelength, calculated with the full numerical model Eq. (\ref{eq:SERS_power}) and using the same normalization as for the sphere. Strikingly, the SERS power exhibits two peaks, at $\approx$ 710 nm and 780 nm. The wavelengths of these peaks correspond to the conditions $\omega_{\text{inc}}-\omega_k \approx \omega_{\text{res}}$ and $\omega_{\text{inc}} \approx \omega_{\text{res}}$, respectively, that maximize the enhancement by the plasmon resonance of either the emitted Stokes photons or of the incident laser radiation (see Eq. (\ref{eq:SERS_power})). A single peak was observed for the spherical nanoparticle because of the larger linewidth of the plasmonic resonance. Additionally, the SERS signal is $\approx$ 70 times larger for the rod than for the sphere, due to a much larger field enhancement (compare Fig. \ref{fig:summary_sphere_rod_dimer} (a) and (d)) and a relatively weak effect of the $1/\lambda^6$ prefactor.

In contrast, above the interband threshold ($\lambda_{\text{inc}}\gtrsim$ 680 nm), the signal-to-background ratio $R_{\text{S-B}}$ increases for longer wavelengths and is generally much smaller for the rod than for the spherical nanoparticle (more than one order of magnitude difference), as shown both by the full numerical model (solid blue line) and by the minimal model (dashed blue line) in Fig. \ref{fig:summary_sphere_rod_dimer} (e). Interestingly, a similar increasing trend for longer wavelengths and more than one order of magnitude reduction is observed for the factor $F_{\boldsymbol{K}}$ in Fig. \ref{fig:summary_sphere_rod_dimer} (f) (rod: $F_{\boldsymbol{K}}\lesssim$ 0.01; sphere: $F_{\boldsymbol{K}}\approx$ 0.2), showing that the signal-to-background reduction is related to a different distribution of the electric field in the nanorod as compared to the spherical nanoparticle. Specifically, Fig. \ref{fig:summary_sphere_rod_dimer} (d) shows that the field induced by the incident radiation inside the nanorod reaches a maximum at the center and becomes smaller close to the hemispherical tips where it is related by the continuity relation to the strong fields outside the nanorod that give rise to SERS. Compared to a system with constant field inside the metal, the larger field at the rod center leads to enhanced background emission through hot-carrier PL, and thus to a reduced signal-to-background ratio.

It is worthwhile to note that an exact comparison between the nanorod and spherical nanoparticle results also needs to consider the effective number of molecules involved in SERS. This number is smaller for the nanorod because the strong fields (and thus the strong SERS enhancement) are found only in the tips regions.

\begin{figure}[ht]
    \centering
    \includegraphics[width= 0.40\textwidth]{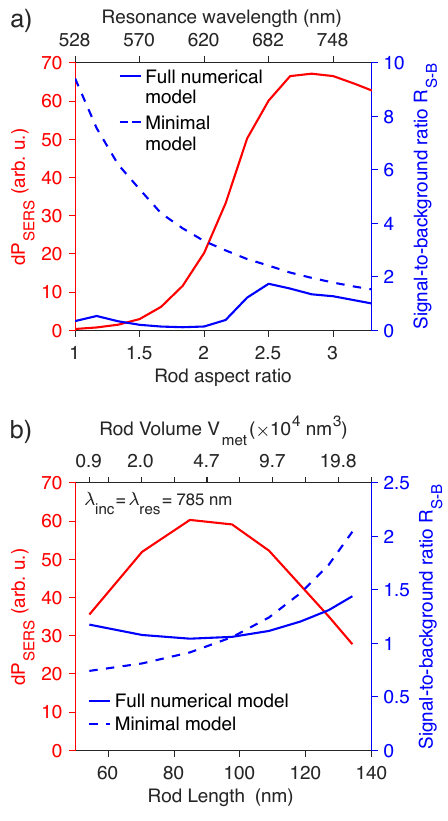}
    \caption{\small{ \textit{Comparison of the SERS and signal-to-background ratio for gold nanorods with various geometries}. 
    a): Emitted SERS power (red lines, left axis) and signal-to-background ratios (blue lines, right axis) as a function of the aspect ratio of the nanorod. The top axis shows the longitudinal plasmon resonance wavelength $\lambda_{\text{res}}$ of the corresponding nanorod, which is also the wavelength of the incident laser ($\lambda_{\text{inc}}=\lambda_{\text{res}}$). The rod diameter is 30 nm for all the rods. 
    b): Emitted SERS power (red lines, left axis) and signal-to-background ratios (blue lines, right axis) as a function of the nanorod length for nanorods resonant at 785 nm. The top axis shows the volume of the corresponding nanorod. For each nanorod, the length and diameter are tuned to keep the same resonance wavelength $\lambda_{\text{res}}=$ 785 nm. This results in nanorods with a nearly constant aspect ratio $\approx$ 3.5. The incident wavelength is fixed to the plasmon resonance ($\lambda_{\text{inc}}=$ 785 nm).  
    In the two panels, the SERS power and the signal-to-background ratio are calculated for the N-O stretching vibrational mode of the nitro group in the 4-NTP molecule, which has a frequency of $\omega_k=$ 1362 cm$^{-1}$. The SERS power is normalized to the maximum SERS power calculated for the spherical nanoparticle in Fig. \ref{fig:summary_sphere_rod_dimer} (a-c). The SERS power is calculated using Eq. (\ref{eq:SERS_power}). The signal-to-background ratio is calculated using Eqs. (\ref{eq:SERS_power}),(\ref{eq:PL_power}) for the full numerical model (solid blue lines) and using Eq. (\ref{eq:minimal_model}) for the minimal model (dashed blue lines). All calculations are performed considering an incident plane wave with direction (resp. polarization) perpendicular (resp. parallel) to the long axis of the nanorod. 
    }
    }  
    \label{fig:gold_rod}
\end{figure}

We analyze next the effect on the signal-to-background ratio $R_{\text{S-B}}$ of varying either the aspect ratio or the length of the nanorod at constant aspect ratio (Fig. \ref{fig:gold_rod}). In this case, the incident wavelength is directly tuned to the resonance wavelength of the nanorods ($\lambda_{\text{inc}}=\lambda_{\text{res}}$). In brief, increasing the aspect ratio (Fig. \ref{fig:gold_rod} (a)) increases the SERS power up to aspect ratios $\approx$ 2.8, above which the SERS power starts to decrease (red line). The reason for this behavior is that increasing the aspect ratio shifts the plasmon resonance toward the near infrared, which increases the field enhancement due to lower non-radiative losses through interband absorption but reduces the SERS power as $1/\lambda^6$ (see discussion at the end of Section \ref{sec:theoretical_model_Raman}). The $\approx$ 2.8 aspect ratio results in the best compromise between these two effects. At the same time, the signal-to-background ratio also reaches a maximum for aspect ratios $\approx$ 2.5 (solid blue line). In this case, though, this optimal value results from the interplay of two different competing effects: (i) the decrease of the intraband contribution to $R_{\text{S-B}}$ across the entire spectral range, as shown by the minimal model (dashed blue line in Fig. \ref{fig:gold_rod} (a)), which is driven by the decrease of $F_{\boldsymbol{K}}$ (not shown), and (ii) the sharp decrease in the exact $R_{\text{S-B}}$ for rods with aspect ratio $<$ 2.5 as their resonance wavelengths fall below the interband threshold ($\lambda_{\text{res}} \leq$ 680 nm).

The effect on the SERS power and signal-to-background ratio of increasing the rod length at nearly constant aspect ratio is shown in Fig. \ref{fig:gold_rod} (b). In these results, the aspect ratio is slightly adjusted to keep the resonance wavelength at 785 nm. We show the rod length on the bottom $x$-axis and the corresponding volume on the top $x$-axis. The SERS power follows a bell-shaped profile with rod length that results from a competition between a larger number of active molecules in SERS for longer rods and larger radiative losses that decrease the field enhancement. At the same time, Fig. \ref{fig:gold_rod} (b) shows that the signal-to-background ratio exhibits little variation with the rod volume (full numerical model: solid blue line; minimal model: dashed blue line). 
Overall, Figs. \ref{fig:gold_rod} (a) and (b) show for all rods considered that the values of $R_{\text{S-B}}$ remain low, typically between 0 and 2, close to the value found in Fig. \ref{fig:theory_experiment_validation} (c). We also find that the minimal model quantitatively captures the trends and values for $\lambda_{\text{inc}} \gtrsim$ 680 nm.

The analysis above confirms the well-understood result that rods can induce absolute SERS powers much higher than when using spherical nanoparticles, and that the rod geometry can be engineered to tune the plasmon resonance to energies avoiding the strong mitigation of the signal-to-background ratio due to interband absorption. In addition, we find that the stronger fields near the center of the particle relative to the surface lead to a decrease of the signal-to-background ratio to values close to unity, even at energies below the interband threshold. 
Importantly, these results indicate that optimizing the SERS signal and the signal-to-background ratio are intrinsically different goals, and evidence the crucial role played by the field distribution within the nanoparticles in the optimization of the signal-to-background ratio. We finally highlight that, differently to spherocylindrical nanorods, elongated prolate spheroids such as nanorices show a constant inner electric field in the electrostatic limit \cite{bohren2008absorption} and could thus represent a better option to maximize simultaneously SERS power and the signal-to-background ratio.
\\

\textit{Gold spherical nanodimer}. Last, we analyze the case of a cavity formed by a dimer made of two spherical gold nanoparticles (Fig. \ref{fig:summary_sphere_rod_dimer} (g-i)). We emphasize that we consider here a single molecule inside the gap. The spherical nanodimer is also representative of other types of plasmonic nanogap cavities, such as nanoparticle-on-mirrors or STM tips over metallic substrates, which stand as established platforms for few- or single-molecule SERS \cite{baumberg2019extreme,hoppener2024tip}. Figure \ref{fig:summary_sphere_rod_dimer} (h) confirms that, as expected, very large emitted SERS powers can be achieved at wavelengths above the interband threshold using realistic nanoparticle diameters and gap widths, as a consequence of a giant electric field in the gap ($|\boldsymbol{K}| \gtrsim$ 400, see Fig. \ref{fig:summary_sphere_rod_dimer} (g)). Notably, a much larger SERS power is achieved with a single molecule in this structure than with a molecular monolayer in the case of a spherical nanoparticle or the nanorod  (compare Figs. \ref{fig:summary_sphere_rod_dimer} (b),(e) and (h), which share the same normalization). Further, the SERS power in Fig. \ref{fig:summary_sphere_rod_dimer} (h) shows two peaks, one at $\approx$ 600 nm and the other at $\approx$ 700 nm, as a consequence of two different plasmonic modes in the structure.

On the other hand, Fig. \ref{fig:summary_sphere_rod_dimer} (h) also shows that signal-to-background values of $R_{\text{S-B}}\gtrsim$ 10 are obtained for the spherical nanoparticles dimer at energies below the interband threshold, $\lambda_{\text{inc}}\gtrsim$ 680 nm (blue solid line: full numerical model; dashed blue line: minimal model). These values are comparable to those obtained for the spherical nanoparticle (Fig. \ref{fig:summary_sphere_rod_dimer} (b)), which is remarkable because the dimer interacts with only a single molecule, while the spherical nanoparticle is covered by a monolayer. Such large $R_{\text{S-B}}$ for the spherical nanoparticles dimer can be understood from the electric field enhancement map presented in Fig. \ref{fig:summary_sphere_rod_dimer} (g), which shows that the electric field in the metal is strongly enhanced in a small volume around the gap (note the logarithmic scale in the figure). Denoting this volume $V_{\text{met}}^{\text{gap}}$ and the maximum field at the inner-side of the interface $|\boldsymbol{K}^{\text{max}}|$, the integral $\int_{V_{\text{met}}} |K_{\text{em}} (\boldsymbol{r})|^2 |K_{\text{inc}}(\boldsymbol{r})|^2 d^3 \boldsymbol{r}$ in Eq. (\ref{eq:F_K}) roughly reduces to $V_{\text{met}}^{\text{gap}} \,  |\boldsymbol{K}^{\text{max}}(\omega_{\text{inc}} - \omega_k)|^2 |\boldsymbol{K}^{\text{max}}(\omega_{\text{inc}})|^2$, so that $F_{\boldsymbol{K}}\approx V_{\text{met}}/V_{\text{met}}^{\text{gap}} \gg 1$. This effect is quantified through full numerical calculations in Fig. \ref{fig:summary_sphere_rod_dimer} (i), which show that $F_{\boldsymbol{K}}$ reaches values that are several orders of magnitude larger than for a spherical nanoparticle or a nanorod. Figure \ref{fig:summary_sphere_rod_dimer} (i) also shows that $F_{\boldsymbol{K}}$ decreases at long wavelength, which explains the decreasing trend of $R_{\text{S-B}}$ for $\lambda_{\text{inc}}\gtrsim$ 680 nm.

Our analysis shows that plasmonic nanogap cavities enable to reach both large SERS powers and signal-to-background ratio with a small number of molecules. Importantly, the comparison of the results obtained with the nanorods and with the spherical nanodimer shows that inhomogeneous fields inside a nanoparticle can lead to either strongly increased or strongly reduced $R_{\text{S-B}}$, depending on the spatial distribution of the strongest fields. For the spherical nanoparticles dimer, the electric field induced by the incident laser is concentrated around the gap, so that its inhomogeneity plays a positive role on the signal-to-background ratio. This conclusion is also expected to hold in small nanogap cavities in which non-local optical effects become important \cite{ciraci2012probing}, as these effects can strongly reduce gap fields and thus the SERS emission but should leave the signal-to-background ratio unaffected.

\section{Conclusion}

In conclusion, we have presented a theoretical framework to  model simultaneously non-resonant molecular SERS and metal photoluminescence from an assembly of molecules in an arbitrary plasmonic resonator. The calculation of the absolute value of the emitted signal through both processes enables us to quantify the signal-to-background ratio, a key magnitude in surface-enhanced Raman spectroscopy. The quantitative agreement found between the signal-to-background ratio obtained from the calculations and available experimental SERS measurements on gold nanorods supports the validity of the theoretical framework, and indicates that metal photoluminescence is likely at the origin of the background of SERS, as the agreement holds even though no other process is considered in the calculations of the background. Based on this good agreement with experiments, the model is applied to study representative plasmonic nanostructures (a spherical nanoparticle, nanorods and a spherical nanodimer), which reveals that the signal-to-background ratio: (i) is mostly independent of the plasmonic resonances of the nanostructure, so that its optimization occurs under very different conditions from those that maximize the SERS signal, (ii) is drastically reduced to values below 1 at incident wavelength below the threshold for interband transitions ($\lesssim$ 680 nm in gold; below 400 nm in silver), and (iii) at wavelength above the interband threshold, is largely governed by the spatial distribution of the electric field inside the metallic resonator. Very large signal-to-background ratios can be obtained when the strongest fields inside the particles are localized next to an interface where molecules are placed, while field localization at the center of the particles is generally detrimental.
In particular, the stronger fields found at the center of nanorods explain why the signal-to-background ratio is found to be limited to values $\lesssim$ 3 in experimental studies of nanorods covered by a molecular monolayer. In contrast, the inhomogeneity of the field is extremely beneficial in the case of the spherical nanoparticle dimer, which elucidates the large ($\approx$ 10) signal-to-background ratios measured in plasmonic nanogap cavities \cite{wang2023geometry}, even at the level of single-molecule detection.

Overall, our results indicate guidelines that can be used to optimize the emitted SERS power and the signal-to-background ratio simultaneously: 1) The main plasmonic resonances of the nanostructures must lie above the interband threshold (in wavelength). 2) The electric field inside the nanostructure must be maximum close to the surface where the near field is also maximum. These two conditions can be typically fulfilled in plasmonic nanogap cavities, which helps to explain why they are widely used in SERS configurations. Therefore, our results clarify the factors underlying the signal-to-background ratio and open new avenues for designing SERS experiments with optimized performance.

\section*{Acknowledgments}

We are grateful to N. Khlebtsov for sharing with us the experimental data presented in Fig. 2 (d). We thank R. A. Boto for helpful discussions. A.L.-P., J.A., and R.E. acknowledge support from grant no. PID2025-170106NB-I00 funded by MICIU/AEI/10.13039/501100011033 and grant no. IT1904-26 from the  Department of Science, Universities, and Innovation of the Basque Government, and acknowledge the
Elkartek Project u4Smart from the Dept. of Economy Development of the Basque Country. A.L.-P acknowledges support from the Juan de la Cierva fellowship no. JDC2024-054665-I funded by MCIU/AEI/10.13039/501100011033 and by the ESF+. During the preparation of this manuscript, the authors used AI tools (Claude) to help with electromagnetic simulations, check the theoretical formalism and improve the readability of the text. Figure \ref{fig:Scheme_SERS_PL} (a) has been generated by AI (ChatGPT).

\section*{Supporting Information}

The Supporting Information provides the detailed derivation of the theoretical framework for calculation of the power emitted by molecular SERS and by metal hot-carrier photoluminescence. It can be found as an Ancillary file associated to this preprint.

\section*{Data Availability Statement}

The data that support the findings of this study are available from the corresponding author upon reasonable request.

\section*{References}

\bibliography{Refs_merged}

\end{document}